\documentclass{raa}            

\usepackage{graphicx,times}             
\usepackage{natbib}
\usepackage{epsfig}
\usepackage{marvosym} 
\usepackage{float}
\usepackage{subcaption} 
\usepackage{changepage}
\usepackage{fullwidth}
\usepackage{tabularx}
\usepackage{booktabs}
\usepackage{siunitx}
\usepackage{threeparttable}
\usepackage{varwidth}
\usepackage{amssymb,amsmath}
\bibpunct{(}{)}{;}{a}{}{,}

\usepackage[scheme=plain]{ctex} 

\usepackage[pagebackref=true]{hyperref}

\begin{document}

  \title{Detailed Study of Eight High-proper-motion Stars Based on OSIRIS/GTC Spectra and Archival Data}

   \volnopage{Vol.0 (202x) No.0, 000--000}      
   \setcounter{page}{1}          

   \author{ Vladimira Irincheva
      \inst{1,*}\footnotetext{$*$Corresponding Author: Vladimira Irincheva, e-mail: virincheva@astro.bas.bg}
   \and Antoaneta Antonova 
      \inst{1}
   \and Stefan Y. Stefanov
      \inst{1,2}
    \and Peter Pessev
        \inst{3}
   }

   \institute{Institute of Astronomy and National Astronomical Observatory, Bulgarian Academy of Sciences, 72 Tsarigradsko shosse Blvd., 1784, Sofia, Bulgaria; {\it virincheva@astro.bas.bg}\\
        \and
             Department of Astronomy, Sofia University "St Kliment Ohridski", 5 James Bourchier Blvd, BG-1164, Sofia, Bulgaria\\
\and
Independent Researcher, 5606 Dintikon, Switzerland\\
\vs \no
   {\small Received 20XX Month Day; accepted 20XX Month Day}
}

\abstract{In this paper we  determine the fundamental parameters of eight poorly studied high-proper-motion dwarfs based on both spectroscopic and photometric data. We used low-resolution OSIRIS/GTC optical spectra, complemented by photometric analysis of catalogue data. For each dwarf in the sample we determined the spectral type and the most important atmospheric parameters -- effective temperature, metallicity and surface gravity. The observed low metallicities, high proper motions, and large distances to the galactic plane indicate that these objects are most likely Population II stars.
}

   \authorrunning{V. Irincheva, et al.}            
   \titlerunning{Detailed Study of Eight High-proper-motion Stars}  

   \maketitle

%
%

\section{Introduction} 

\noindent
Studying the properties of low-mass stars is crucial for the development of many astronomical fields.
Red dwarfs are the most common class of stars in the Milky Way, constituting around 70\% of the total stellar population \citep{2010AJ....139.2679B}. Determining their fundamental parameters (effective temperature, surface gravity, metallicity) with high precision is necessary for creating complete and detailed stellar catalogues. 
At the same time, high-proper-motion nearby stars can be studied with high precision, thus broadening our understanding of the kinematics and chemical composition of the solar neighbourhood. Meanwhile, high-proper-motion stars that are further away are often old and metal-poor halo members that can provide useful information about the structure and dynamics of the Milky Way \citep{1990ApJ...357..435C}.

\noindent
In recent years, there has been a rise in the number of tools available for fast and accurate classification. Libraries such as PyHammer \citep{2017AAS...22924035K, 2020ApJS..249...34R}, PHOENIX \citep{2013A&A...553A...6H}, MARCS \citep{Gustafsson2008}, BOSZ \citep{2024A&A...688A.197M}, and many others have allowed this process to become semi-automatic. 

\noindent
Having precise measurements of the atmospheric parameters can be of great aid in the study of the magnetic activity of low-mass stars and in the search for potential exoplanets around them \citep{2019AJ....158...56H, 2019A&A...626A..86S, 2013A&A...558A.106M, 2018ASSP...49..225A}. Low-mass stars are among the most promising candidates for exoplanet detection, as they are favoured by both the RV and the transit methods due to the higher signal amplitudes \citep{2013A&A...549A.109B, 2010exop.book...55W}. Furthermore, they are typically characterised by strong magnetic activity, which can present itself in the form of starspots, flares, or chromospheric emission \citep{2005LRSP....2....8B, 2021A&ARv..29....1K}. The signals produced by these phenomena and by an orbiting exoplanet are similar in strength; therefore, having a detailed knowledge of the stellar parameters is crucial for the further analysis of such systems \citep{2015MNRAS.452.2269R}.

\noindent
This study is a follow-up of the work presented in \citet{2025Univ...11..340A}. There, the authors reported on the observations of the dwarf carbon star LSR J2105+2514. In search of more such objects, low-resolution OSIRIS/GTC spectra were obtained for eight high-proper-motion candidates aiming to perform spectral classifications and measure their atmospheric parameters. Finally, we determined which stellar population this group belongs to based on the inferred heights above the galactic plane and metallicities. 

\noindent
A detailed description of the target selection, observations, and data reduction can be found in Section 2. In Section 3 we use different spectral model libraries to determine the spectral classes and fundamental parameters of the studied objects. The results are presented in Section 4 and discussed in Section 5.

\section{Target Selection, Observations and Data Reduction}

\subsection{Target Selection}

As mentioned above, the target selection was aimed at potential candidates for dwarf carbon (dC) stars. The specific criteria used are listed below:

\begin{itemize}
  \item The targets should be situated outside the 3$\sigma$ region where the ``normal'' M and L dwarfs are on the 2MASS colour-colour diagram. This criterium is based on the study of \citet{Downes2004}, who showed that such objects are mostly indistinguishable from M and L dwarfs only based on IR colours (see their Fig. 5), but some are situated below the M and L dwarfs, i.e. the 2MASS $(J-H)$ colour should be ``bluer'' for the dC stars. The different band strengths due to different C/O ratios and/or metallicities of dC stars can cause a shift in their optical and NIR colours compared to normal, oxygen rich main sequence dwarfs.
  
  \item The proper motions of the objects should be greater than $100$\,mas\,yr$^{-1}$. This criterion is required to exclude more distant dwarfs and red giants. The proper motions were acquired from the 2MASS catalogue \citep{2006AJ....131.1163S} and WISE \citep{2020ipac.data.I142W}. However, it turns out that the distances to the objects in the current sample are much larger than expected, and they are not nearby stars. This will be discussed in more detail later on.
  
  \item Only targets with $J$ magnitudes that satisfy $10 < J < 16$ were considered. Objects brighter than this are likely to have already been characterised, whereas obtaining a spectrum for fainter dwarfs under the requirements of the proposal (poor weather conditions, short exposures) would have been challenging. 
\end{itemize}

\noindent
Following these criteria, a total of 8 objects were observed.

\subsection{Observations and Data Reduction}

The observations were carried out in queue mode in semester 2017B under program GTC75-17B (P.I. P.Pessev) with the OSIRIS instrument (Optical System for Imaging and Low Resolution Spectroscopy) \citep{2003SPIE.4841.1739C, 2010ASSP...14...15C}, mounted on the 10.4\,m Gran Telescopio Canarias (GTC) at the Roque de Los Muchachos Observatory on the La Palma island, Canary Islands, Spain. The observing blocks were executed before the transition to OSIRIS+ configuration/upgrade of the instrument, which officially took place on January 1st 2023. Therefore, details of observations, instrument configurations, and data reduction presented in the current work should not be applied to more recent data, acquired with OSIRIS+. The OSIRIS spectrograph was mounted at the GTC Nasmyth B focal station, ensuring exceptional instrument stability and allowing acquisition of calibration frames once per night per observing configuration (usually during morning twilight).

\noindent
In the period of observations (see Table \ref{tab:obs_log}) the focal plane of OSIRIS consisted of two 4k × 2k e2v CCD44–82 detectors, providing a $7.8\times 7.8$\,arcmin$^2$ unvignetted field of view in direct imaging mode (with a plate scale of 0.127\,arcsec\,pix$^{-1}$). The standard operation mode of the instrument ($2\times2$ binning mode, 100\,kHz readout speed) was used to optimize the signal-to-noise ratio and decrease the readout overhead of the detectors. We utilised the OSIRIS R1000B (blue) and R1000R (red) grisms. Their parameters are given below:
\begin{itemize}
   \item R1000B grism: wavelength range 3630\,\AA--7500\,\AA; centered on: 5510\,\AA; $R \sim 1018$ \\( or $\sim$ 2.12\,\AA\,px$^{-1}$ in $2\times2$ binning); maximum quantum efficiency $\sim$ 65\%
   
    \item R1000R grism: wavelength range 5100\,\AA--10000\,\AA; centered on: 7510\,\AA; $R\sim 1122$ \\ ( or $\sim $ 2.62\,\AA\,px$^{-1}$ in $2 \times 2$ binning); maximum quantum efficiency $\sim$ 65\%
\end{itemize}

\noindent
For almost all stars in the current sample, the obtained spectra were in the red and blue range, excluding 2MASS J10392877-0715331, which only has a spectrum from 5100 to 10000\,\AA. The observation log can be found in Table \ref{tab:obs_log}. The 1.23\,arcsec-wide slit was utilized, oriented at the parallactic angle to minimise losses due to atmospheric dispersion. The resulting resolution, measured on arc lines, was $R\,\sim\,700$ in the approximate 3500--8000\,\AA~spectral range.

\noindent
The spectra were reduced with the IDL (Interactive Data Language) software package following standard procedures \citep{1995ASPC...77..437L}, using a script specifically designed for OSIRIS spectra. Flux calibration was made using standard stars with well known spectral energy distributions. The resultant spectra are shown in Figures \ref{fig:ms2026-0620fig1}, \ref{fig:ms2026-0620fig2} and \ref{fig:ms2026-0620fig3}.

\begin{table}[H]

\caption{Observation Log for the Eight High-proper-motion Dwarfs. \label{tab:obs_log}}


\begin{adjustwidth}{-0.1\textwidth}{-0.1\textwidth}
\centering


\setlength{\tabcolsep}{6pt}

\renewcommand{\arraystretch}{1.2}

\begin{threeparttable}
\begin{tabular}{llllccc}


\toprule

\textbf{2MASS ID} & \textbf{RA [J2000]} & \textbf{Dec [J2000]} &
\textbf{pm [mas\,yr$^{-1}$]} & \textbf{Observ. Date} & \textbf{Grism} & \textbf{Exposure [s]}\\

\midrule

\mbox{J10392877-0715331} & 159.869893 & -07.259219 & 210.1,
-299.9$^{1}$&  2017-12-15 &   R  & 3 X 500 \\
\mbox{J08052401+0119568} &  121.350076  &   +01.332469 &   15.6,
-109.0$^{1}$ &  2017-12-03 &   B  & 2 X 1400 \\
                    &              &               &
&  2017-12-04 &   R  & 2 X 1400 \\
\mbox{J08242621+0507584} &  126.109247  &   +05.132895 &  102.9,
-79.0$^{2}$&   2017-12-05 &   B  & 2 X 674 \\
                    &              &               &
&  2017-12-04 &   R  & 2 X 674  \\
\mbox{J11172768+1236201} &  169.365344  &   +12.605594 &   17.0,
-163.9$^{1}$&  2017-12-04 &   B  & 2 x 360   \\
                    &              &               &
&  2017-12-04 &   R  & 2 X 120  \\

\mbox{J13262496+0547032} &  201.604024  &   +05.784232 &  -98.5,
-58.9$^{1}$&   2017-12-04 &   B  & 2 x 120     \\
                    &              &               &
&  2017-12-04 &   R  & 2 X 60  \\
\mbox{J14335012+0438461} &  218.458868  &   +04.646151 &    7.9,
-149.5$^{1}$&  2018-01-22 &   B  & 2 x 1400   \\
                    &              &               &
&  2018-01-22 &   R  & 2 X 700  \\
\mbox{J17202427+1014397} &  260.101129  &   +10.244363 & -144.2,
-157.4$^{1}$&  2017-09-19 &   B  & 2 x 674       \\
                    &              &               &
&  2017-09-19 &   R  & 2 X 674  \\
\mbox{J21132391+1028051} &  318.349624  &   +10.468104 &   59.5,
-177.5$^{1}$&  2017-09-19 &   B  & 2 x 360    \\
                    &              &               &
&  2017-09-19 &   R  & 2 X 120  \\

\bottomrule

\end{tabular}

\begin{tablenotes}
      \small
      \item Notes: The first three columns contain the 2MASS ID and the J2000 equatorial coordinates of each object. Column four shows the proper
      motion components. The observation date, used grism and exposure time are listed in columns five to seven, respectively.
\end{tablenotes}
$^{1}$ \cite{2010AJ....139.2440R}; \\
$^{2}$ \cite{2013yCat.1324....0S}; \\

\end{threeparttable}

\end{adjustwidth}


\end{table}

\subsection{Archival data}
We used the VizieR database \citep{vizier} and the 2MASS identifiers to collect archival data for our objects. The corresponding Gaia IDs were also recovered. Table \ref{tab:a1} shows the $G$, $BP$, and $RP$ Gaia DR3 magnitudes for each star, as well as the applied search radius $r$. The 2MASS NIR and WISE MIR magnitudes are presented in Table \ref{tab:a2}. The $J$, $H$ and $K$ 2MASS magnitudes were the ones used in the selection criteria described in Section 2.1, which aimed at finding more dwarf carbon stars. For four of our objects, UKIDSS \citep{Lawrence2007} $J$, $H$, and $K$ data were also available (shown in Table \ref{tab:a5}). 

\noindent
A closer inspection of the $(J-H)$ and $(H-K)$ colours from both catalogues reveals that the 2MASS colours have significantly larger errors (Table \ref{tab:a6}). This was likely why our targets were originally considered dwarf carbon star candidates. The improved UKIDSS colour estimates show that they lie in the region of typical low-mass main-sequence dwarfs on a $(J-H)$ vs $(H-K)$ diagram. This is likely also the case for the remaining four targets that have not been observed by UKIDSS.

\noindent
A more precise calculation of the distances was performed using data from Gaia DR1, DR2, and DR3 \citep{GaiaDR1_2016, GaiaCollaboration2016Mission, GaiaDR2_2018, GaiaDR3_2023}. The results can be found in Table~\ref{tab:a3}. The different values correspond to either parallax or photometric measurements and are consistent with each other within the specified errors. A final weighted mean estimate for the distance was obtained for each dwarf (shown in column six). These results were subsequently used for calculating the absolute 2MASS and Gaia optical magnitudes (Table \ref{tab:a4}).

\noindent
The collected archival data and the observed spectra were used to determine the spectral type, atmospheric parameters, bolometric magnitudes, and heights above the galactic plane of our targets. This process is described in detail in the sections below.

\section{Spectral Classification and Atmospheric Parameters}

\noindent
We constructed a full observed spectrum for each dwarf in the range 3600\,\AA--9200\,\AA~by combining the red and blue grism data. The only exception was J10392877-0715331, for which only a spectrum in the range 5100\,\AA--10000\,\AA ~was available (see Table \ref{tab:obs_log}). The spectral classification was performed using the PyHammer method and spectral libraries \citep{2017AAS...22924035K, 2020ApJS..249...34R}. We compared the observed spectra with theoretical models from the SVO spectral libraries \citep{2008asvo.proc..179R} in order to determine the atmospheric parameters. For each object a spectral type was also subsequently assigned based on the obtained effective temperatures. The 9000\,\AA--10000\,\AA ~wavelength range was omitted from the observed spectra during the analysis due to the presence of atmospheric water absorption lines and a decrease in the camera chip sensitivity.

\subsection{PyHammer}

PyHammer2.0 \citep{2017AAS...22924035K, 2020ApJS..249...34R} has an empirical spectral library that allows quick and accurate spectral classification. The templates are constructed using SDSS data and cover a wavelength range from 3650\,\AA~to 10200\,\AA.

\noindent
They have a resolution of $R$\,$\sim$\,2000 and vary in metallicity from $-2.0$ to $+1.0$. The subsequent comparison between the observed and template flux was performed using a Python script written by our group specifically for this task. First, the fluxes were normalized in an appropriate wavelength range (7950\,\AA--8000\,\AA~for the late-M types, 7450\,\AA--7500\,\AA~for the early-M and 6000\,\AA--6100\,\AA~for the rest). This was done to ensure that there is a pseudo-continuum in the observed spectrum and that the normalization window does not coincide with an absorption line feature.

\begin{figure}[H]
    \centering
    \includegraphics[width=\textwidth]{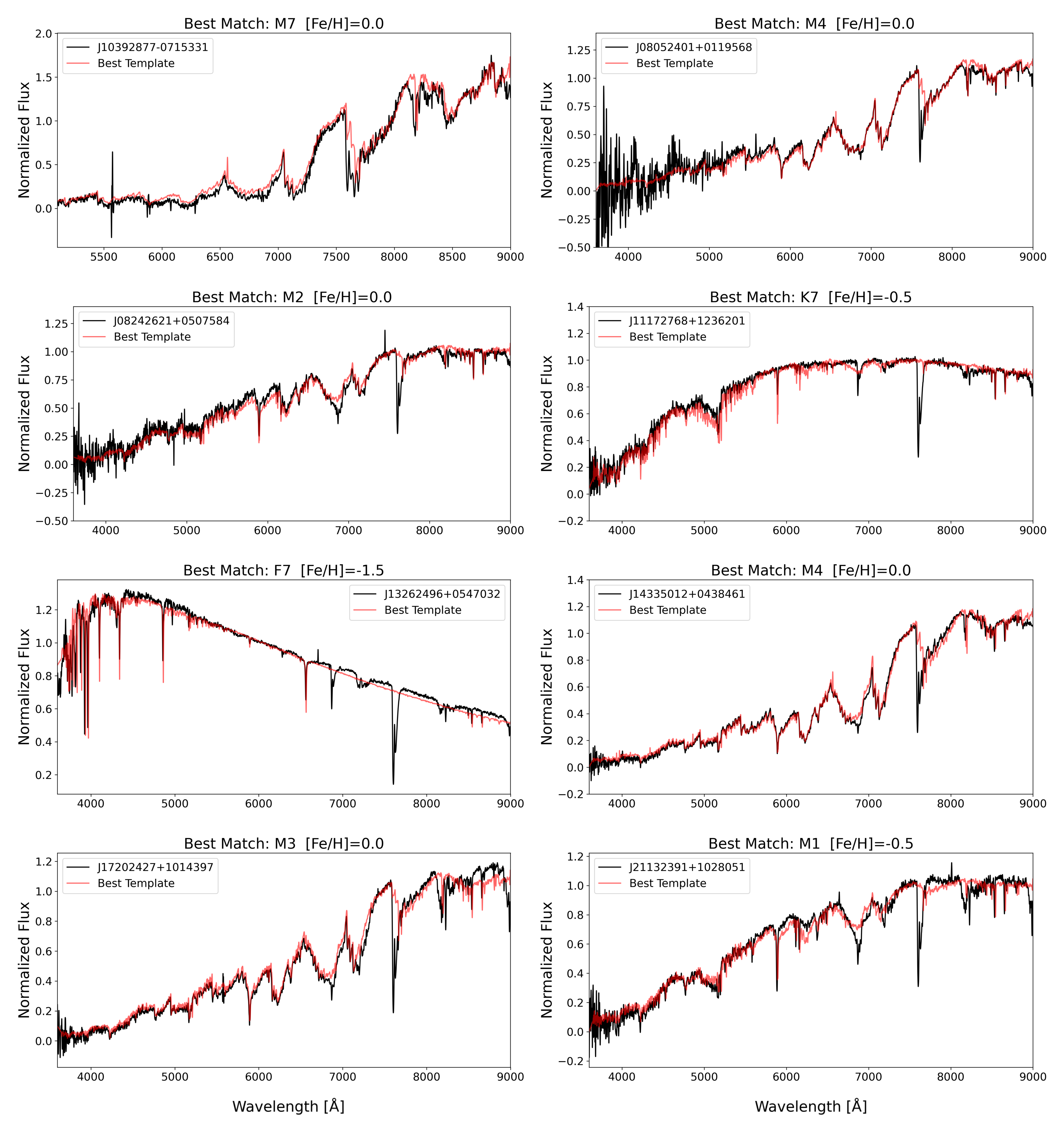}
    \caption{Comparison between the observed spectra (black) and the theoretical PyHammer models (red). For each object, the resulting spectral class and metallicity are shown. }\label{fig:ms2026-0620fig1}
\end{figure}

\noindent
Then, for each template, we computed $\chi^2$, as well as an index score. The index score is the squared difference between the observed and model spectra at the location of specific spectral lines typical for late-type stars. Finally, all templates were assigned a final grade equal to $\chi^2$ plus ten times the index score -- the best-matching model spectrum was the one with the lowest grade. The factor of 10 was chosen when computing the final grade so that more weight was added to the index score when determining the best model spectrum -- otherwise it would have been negligible compared to the $\chi^2$. In this way we have ensured that both the continuum and the defined spectral line indices were used in the comparison. The observed spectra and the best-fit PyHammer templates can be found in Figure \ref{fig:ms2026-0620fig1}.

\newpage

\subsection{SVO theoretical model spectra}

\noindent
We used four different model libraries from the SVO Theoretical Spectra Server to determine the stellar parameters -- CIFITS, BT-Settl, BT-Cond and NextGen \citep{2012RSPTA.370.2765A, Hauschildt1999NextGen}. The CIFITS library offers variations in the effective temperature and $\log{g}$, while the other three model libraries also cover different metallicity values. They are very suitable for low-mass stars as they incorporate the most common molecular absorption bands (TiO, VO, CO and water vapour). Processes such as dust setting and condensation are also included. The downloaded models used in this study covered the following parameter ranges: $2600$\,K\,$<{T_\mathrm{eff}}<6700$\,K, $3.5<$\,$\log{g}$\,$< 6.0$ and $-4.0<\mathrm{[Fe/H]}<0.0$. 

\begin{figure}[H]
    \centering
    \hspace*{-0.8cm}
    \includegraphics[width=1.12\textwidth]{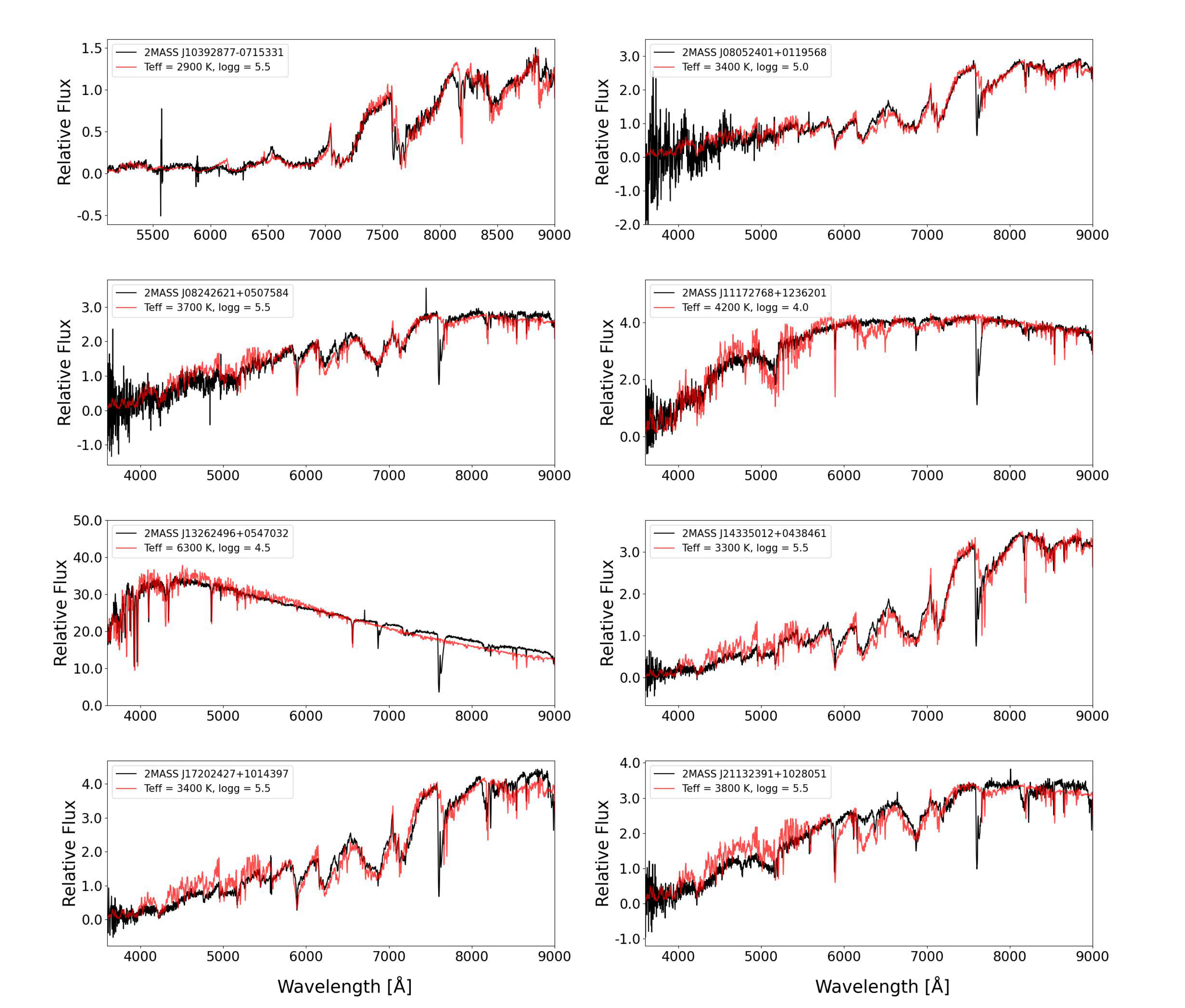}
    \caption{Comparison between the observed spectra (black) and the theoretical CIFITS models (red). For each object, the resulting effective temperature and $\log{g}$ are shown.}\label{fig:ms2026-0620fig2}
\end{figure}

\newpage

\begin{figure}[H]
    \centering
    \hspace*{-0.8cm}
    \includegraphics[width=1.12\textwidth]{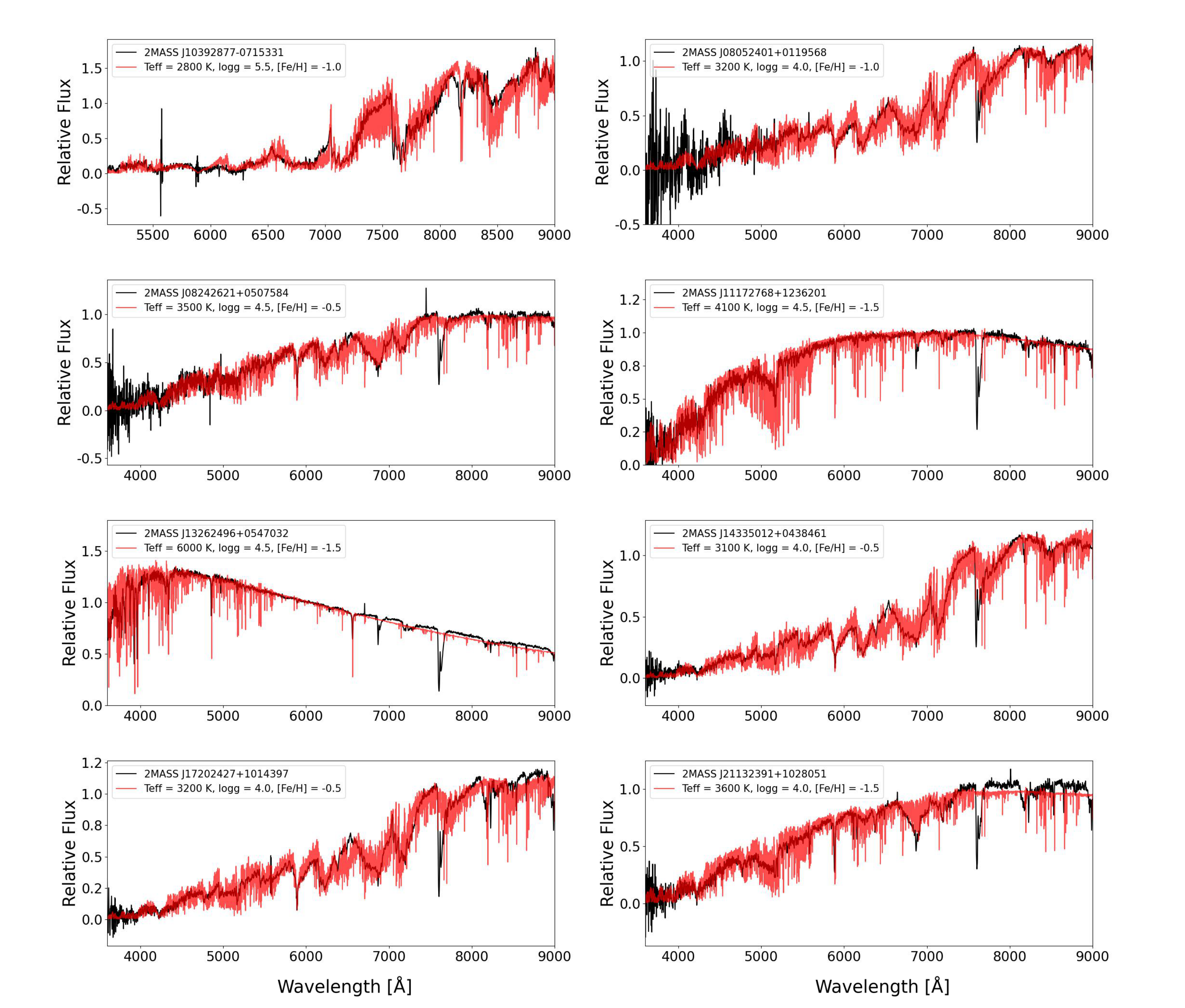}
    \caption{Comparison between the observed spectra (black) and the theoretical BT-Settl models (red). For each object, the resulting effective temperature, $\log{g}$ and metallicity are shown.}\label{fig:ms2026-0620fig3}
\end{figure}

\begin{figure}[H]
    \centering
    \hspace*{-0.8cm}
    \includegraphics[width=1.12\textwidth]{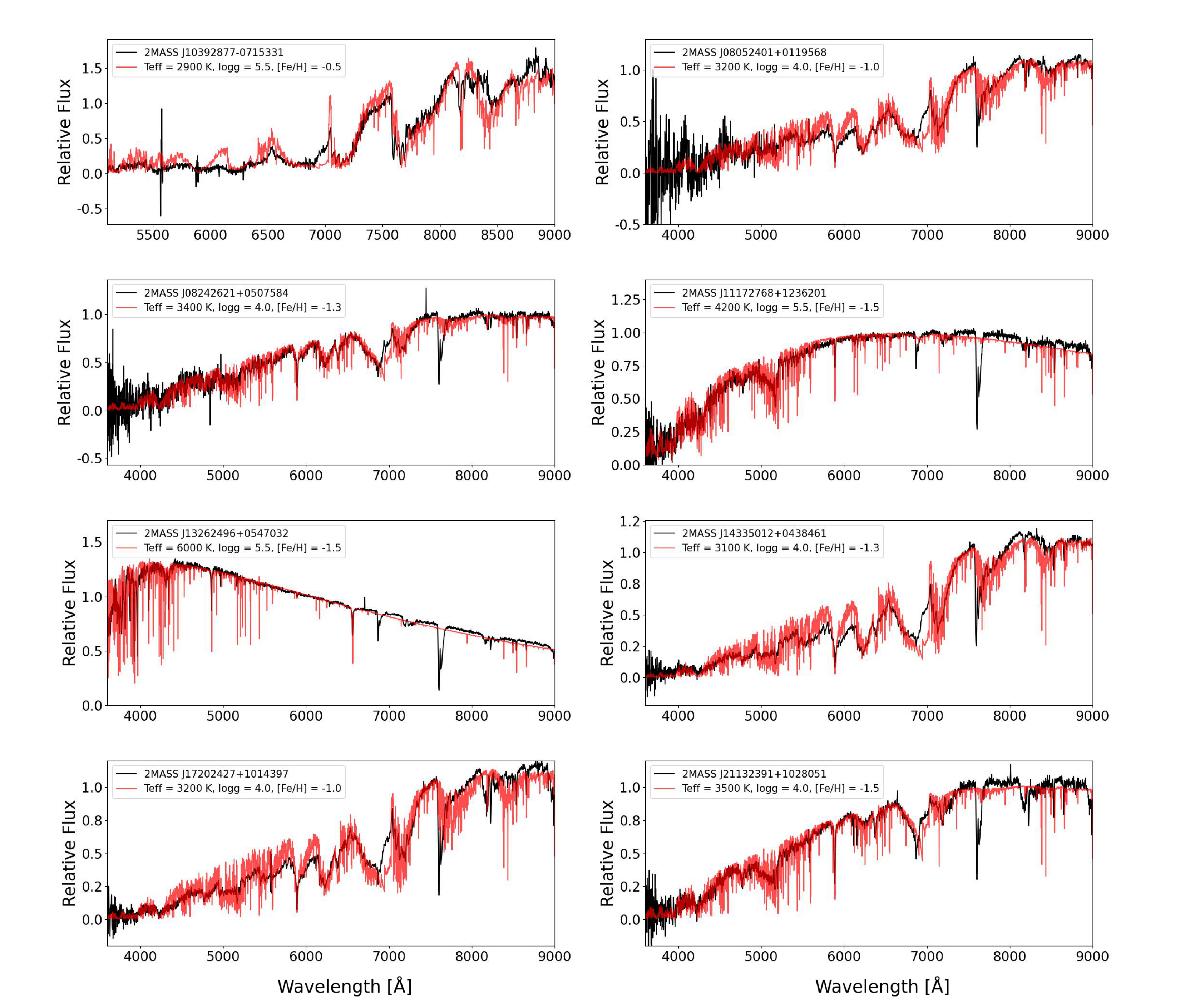}
    \caption{Comparison between the observed spectra (black) and the theoretical NextGen models (red). For each object, the resulting effective temperature, $\log{g}$ and metallicity are shown.}\label{fig:ms2026-0620fig4}
\end{figure}

\noindent
We used a Gaussian kernel to reduce the templates to our desired resolution ($R=1000$). The models were interpolated in the range 3600\,\AA~to 9000\,\AA~to match the observed spectra. The only exception was J10392877-0715331, which encompasses a wavelength range from 5200\,\AA~to 9000\,\AA. A smoothing Savitzky–Golay filter was also applied. We chose a small frame size (21) in order to retain the spectral features. We followed a similar procedure to the one outlined in Section 3.1., in order to obtain the best-fit models. The BT-Settl and BT-Cond libraries yielded identical results for the stellar parameters, hence only the results from the former are presented in this paper. This can be attributed to the fact that almost all of the studied objects were hotter than standard late-type M-dwarfs and neither dust settling nor condensation plays a significant role in the formation of the spectral features. The best-fit templates from each spectral library are shown in Figures \ref{fig:ms2026-0620fig2}, \ref{fig:ms2026-0620fig3}, and \ref{fig:ms2026-0620fig4}.

\newpage

\subsection{AstroARIADNE}

Aside from direct comparison with synthetic spectra, stellar parameters of our targets can be estimated by fitting their spectral energy distributions (SEDs) from archival photometric measurements in different bands. For seven of the eight stars studied in this work, we estimated stellar fundamental and atmospheric properties using the Python-based package \texttt{ARIADNE} \citep[spectrAl eneRgy dIstribution bAyesian moDel averagiNg fittEr; ][]{ARIADNE}. This tool is an SED fitting framework that automatically queries archival photometric measurements accessible via VizieR\footnote{\url{http://vizier.u-strasbg.fr/}} and MAST\footnote{\url{https://archive.stsci.edu/}}. For our targets, we used the following bands: Johnson $B$ and $V$; \textit{Gaia} Data Release~2 $G$, $BP$, and $RP$; TESS (Transiting Exoplanet Survey Satellite); 2MASS $J$, $H$, and $K$; and WISE $W1$ and $W2$. These measurements were fitted with atmosphere models from PHOENIX v2 \citep{Husser2013}, BT-Settl, BT-NextGen, BT-Cond \citep{Hauschildt1999, Allard2012}, \cite{Castelli&Kurucz2003}, and \cite{Kurucz1993}. We adopt a Gaussian prior on the stellar distance, centered on the value reported by \citet{Bailer-Jones2021}, with a standard deviation equal to five times the larger of the uncertainties. For the interstellar extinction, we use a uniform prior ranging from zero to the maximum line-of-sight extinction, estimated from the galactic dust maps of \citet{Schlafly&Finkbeiner2011} through the \texttt{dustmaps}\footnote{\url{https://github.com/gregreen/dustmaps}} Python package \citep{Green2018}. We successfully ran \texttt{ARIADNE} for 7 of the 8 stars in this study, except 2MASS~J17202427+1014397, where there were not enough archival photometric measurements available.

\noindent
SED fitting of photometric measurements exhibits only weak sensitivity to $\log{g}$ and [Fe/H], preventing these quantities from being tightly constrained. Nevertheless, because it is independent of the acquired GTC spectra, it provides a consistency check through an entirely separate methodology.

\section{Results}

\subsection{Spectral classification}

The spectral types for the stars in our sample can be found in Table \ref{tab:sp_types}. As the SVO theoretical model libraries do not offer direct spectral classification, the spectral types in all columns except column 2 were assigned based on the temperatures in Table \ref{tab:temp} following the boundaries presented in \citet{Peacut_Mamajek_2013}. As we can see, most of the targets fall into the category of early-type M-dwarfs.  

\begin{table}[H]

\caption{Spectral Classification\label{tab:sp_types}.}


\begin{adjustwidth}{0cm}{0cm}
\centering


\setlength{\tabcolsep}{6pt}

\renewcommand{\arraystretch}{1.2}
\begin{threeparttable}
\begin{tabular}{lccccc}


\toprule

\textbf{2MASS ID} & \textbf{PyHammer} & \textbf{CIFITS} & \textbf{BT-Settl} &
\textbf{NextGen} & \textbf{ARIADNE}\\

\textbf{} &\textbf{SpT} &\textbf{SpT} & \textbf{SpT} &
\textbf{SpT} &\textbf{SpT} \\

\midrule

\mbox{J10392877-0715331} & M$7\pm1$ & M$6\pm1$ & M$6\pm1$ & M$6\pm1$ & M$6\pm1$ \\

\mbox{J08052401+0119568} & M$4\pm1$ & M$3\pm1$ & M$4\pm1$ & M$4\pm1$ & M$4\pm1$ \\

\mbox{J08242621+0507584} & M$2\pm1$ & M$1\pm1$ & M$2\pm1$ & M$3\pm1$ & M$2\pm1$ \\

\mbox{J11172768+1236201} & K$7\pm1$ & K$6\pm1$ & K$7\pm1$ & K$6\pm1$ & K$6\pm1$ \\

\mbox{J13262496+0547032} & F$7\pm1$ & F$6\pm1$ & F$9\pm1$ & F$9\pm1$ & F$9\pm1$ \\

\mbox{J14335012+0438461} & M$4\pm1$ & M$4\pm1$ & M$5\pm1$ & M$5\pm1$ & M$4\pm1$ \\

\mbox{J17202427+1014397} & M$3\pm1$ & M$3\pm1$ & M$4\pm1$ & M$4\pm1$ & {} \\

\mbox{J21132391+1028051} & M$1\pm1$ & M$0\pm1$ & M$2\pm1$ & M$2\pm1$ & M$1\pm1$ \\

\bottomrule

\end{tabular}
\begin{tablenotes}
      \small
      \item Notes: The first column contains the 2MASS identifications of the objects. Column two presents the assigned spectral classes using PyHammer templates. The results for the CIFITS, BT-Settl and NextGen model libraries can be found in columns three to five. The \texttt{ARIADNE} photometric estimates are shown in column six.
\end{tablenotes}
\end{threeparttable}

\end{adjustwidth}

\end{table}

\noindent
 Two of the stars in the sample (J11172768+1236201 and J13262496+0547032) are significantly hotter, and J10392877-0715331 is a late-type M-dwarf. The assigned spectral types for each object are in good agreement with each other. In the cases where there is a slight deviation, we can observe that the difference in effective temperatures never exceeds 300\,K (see Table \ref{tab:temp}). 

\subsection{Atmospheric parameters}

The values for the effective temperatures are presented in Table \ref{tab:temp}. We observe that for most objects the results are consistent with each other within the error limits. The BT-Settl and NextGen libraries produce temperatures statistically lower by 100-200\,K compared to CIFITS due to the inclusion of metallicity in these models. The CIFITS models do not contain information on metallicities, while the other two spectral libraries do, which is the most likely reason for the difference in the determined temperatures. This is further supported by the much closer temperature values determined using the BT-Settl and NextGen models. As for the errors themselves, they are based on the steps in temperature each model offers. The \texttt{ARIADNE} photometric estimates are also in good agreement with the values obtained from spectral analysis. 

\begin{table}[H]

\caption{Effective Temperature.\label{tab:temp}}


\begin{adjustwidth}{0cm}{0cm}
\centering


\setlength{\tabcolsep}{6pt}

\renewcommand{\arraystretch}{1.2}

\begin{threeparttable}
\begin{tabular}{lcccc}


\toprule

\textbf{2MASS ID} & \textbf{CIFITS} & \textbf{BT-Settl} &
\textbf{NextGen} & \textbf{ARIADNE}\\

\textbf{} &\textbf{$\bm{T_{\mathrm{eff}}}$ [K]} &\textbf{$\bm{T_{\mathrm{eff}}}$ [K]} & \textbf{$\bm{T_{\mathrm{eff}}}$ [K]} &
\textbf{$\bm{T_{\mathrm{eff}}}$ [K]}\\

\midrule

\mbox{J10392877-0715331} & $2900\pm100$ & $2800\pm100$ & $2900\pm100$ & $2800^{+120}_{-90}$ \\

\mbox{J08052401+0119568} & $3400\pm100$ & $3200\pm200$ & $3200\pm100$ & $3300^{+120}_{-70}$ \\

\mbox{J08242621+0507584} & $3700\pm100$ & $3500\pm100$ & $3400\pm100$ & $3600^{+100}_{-70}$ \\

\mbox{J11172768+1236201} & $4200\pm100$ & $4100\pm100$ & $4200\pm100$ & $4200^{+150}_{-100}$  \\

\mbox{J13262496+0547032} & $6300\pm100$ & $6000\pm100$ & $6000\pm100$ & $6000^{+130}_{-100}$ \\

\mbox{J14335012+0438461} & $3300\pm100$ & $3100\pm100$ & $3100\pm100$ & $3300^{+80}_{-100}$ \\

\mbox{J17202427+1014397} & $3400\pm100$ & $3200\pm100$ & $3200\pm100$ & {} \\

\mbox{J21132391+1028051}  & $3800\pm100$ & $3600\pm100$ & $3500\pm100$ & $3800^{+100}_{-120}$ \\

\bottomrule

\end{tabular}

\begin{tablenotes}
      \small
      \item Notes: The first column contains the 2MASS identifications of the objects. The results for the CIFITS, BT-Settl and NextGen model libraries can be found in columns two to four. The \texttt{ARIADNE} photometric estimates are shown in column five.
\end{tablenotes}

\end{threeparttable}

\end{adjustwidth}


\end{table}

\begin{table}[H]

\caption{Log\,${g}$\label{tab:logg}.}


\centering


\setlength{\tabcolsep}{6pt}

\renewcommand{\arraystretch}{1.2}

\begin{threeparttable}
\begin{tabular}{lcccc}


\toprule

\textbf{2MASS ID} & \textbf{CIFITS} & \textbf{BT-Settl} &
\textbf{NextGen} & \textbf{ARIADNE}\\

\textbf{} & $\bm{\log{g}}$ \textbf{[cm\,s$^{-2}$]} &$\bm{\log{g}}$ \textbf{[cm\,s$^{-2}$]} & $\bm{\log{g}}$ \textbf{[cm\,s$^{-2}$]} &
$\bm{\log{g}}$ \textbf{[cm\,s$^{-2}$]}\\

\midrule

\mbox{J10392877-0715331} & $5.5\pm0.5$ & $5.5\pm0.5$ & $5.5\pm0.5$ & $5.7^{+0.3}_{-1.5}$ \\

\mbox{J08052401+0119568} & $5.0\pm0.5$ & $4.0\pm0.5$ & $4.0\pm0.5$ & $5.2^{+0.8}_{-1.1}$ \\

\mbox{J08242621+0507584} & $5.5\pm0.5$ & $4.5\pm0.5$ & $4.0\pm0.5$ & $5.3^{+0.8}_{-0.9}$ \\

\mbox{J11172768+1236201} & $4.0\pm0.5$ & $4.5\pm1.0$ & $5.5\pm0.5$ & $5.2^{+0.4}_{-1.1}$ \\

\mbox{J13262496+0547032} & $4.5\pm0.5$ & $4.5\pm0.5$ & $5.5\pm0.5$ & $3.7^{+2.2}_{-0.3}$ \\

\mbox{J14335012+0438461} & $5.5\pm0.5$ & $4.0\pm0.5$ & $4.0\pm0.5$ & $4.6^{+1.3}_{-1.0}$ \\

\mbox{J17202427+1014397} & $5.5\pm0.5$ & $4.0\pm0.5$ & $4.0\pm0.5$ & {} \\

\mbox{J21132391+1028051}  & $5.5\pm0.5$ & $4.0\pm0.5$ & $4.0\pm0.5$ & $5.9^{+0.2}_{-1.0}$ \\

\bottomrule

\end{tabular}
\begin{tablenotes}
      \small
      \item Notes: The first column contains the 2MASS identifications of the objects. The results for the CIFITS, BT-Settl and NextGen model libraries can be found in columns two to four. The \texttt{ARIADNE} photometric estimates are shown in column five.
\end{tablenotes}
\end{threeparttable}



\end{table}

\noindent
The best-fit surface gravities can be found in Table \ref{tab:logg}. They all fall into the range $4.0-5.5$, which is typical for field main-sequence dwarfs with ages between 0.1 and 10\,Gyr \citep{1994ASPC...64..528B}. Almost all obtained values are consistent within one sigma. Here we can notice that the libraries that allow changes in the metallicity, BT-Settl and NextGen, provide lower values for the surface gravity compared to CIFITS due to the metallicity-gravity degeneracy. Even with the variations, the $\log{g}$ results suggest that the observed targets are main-sequence stars.

\noindent
Table \ref{tab:met} shows the obtained metallicities for all targets. For most of the late spectral types, PyHammer offers only three templates with different metallicity values: 0.5, 0.0, and -0.5 (only 0.5 and 0.0 for spectral type M4). Our script found the best-matching fit among them, but the true metallicity could be outside this range; therefore, the values obtained from the other model libraries are more reliable. It can be noted that all objects have low metallicities, suggesting that they are very old and can have ages up to 10\,Gyr. This, along with the high proper motions, strongly implies that the observed dwarfs are most likely Population II stars.

\begin{table}[H]

\caption{Metallicity\label{tab:met}.}


\begin{adjustwidth}{0cm}{0cm}
\centering


\setlength{\tabcolsep}{6pt}

\renewcommand{\arraystretch}{1.2}

\begin{threeparttable}

\begin{tabular}{lcccc}


\toprule

\textbf{2MASS ID} & \textbf{PyHammer} & \textbf{BT-Settl} &
\textbf{NextGen} & \textbf{ARIADNE}\\

\textbf{} &\textbf{[Fe/H]} &\textbf{[Fe/H]} & \textbf{[Fe/H]} &
\textbf{[Fe/H]}\\

\midrule

\mbox{J10392877-0715331} & $0.0^{*}$ & $-1.0\pm0.5$ & $-0.5\pm0.4$ &  $-0.8^{+0.7}_{-0.4}$ \\

\mbox{J08052401+0119568} & $0.0^{*}$ & $-1.0\pm1.0$ & $-1.0\pm0.4$ &  $0.3^{+0.3}_{-0.8}$ \\

\mbox{J08242621+0507584} & $0.0^{*}$ & $-0.5\pm1.0$ & $-1.3\pm0.4$ &  $-0.6^{+0.4}_{-0.6}$ \\

\mbox{J11172768+1236201} & $-0.5$ & $-1.5\pm0.5$ & $-1.5\pm0.4$ &  $-0.5^{+0.6}_{-0.8}$ \\

\mbox{J13262496+0547032} & $-1.5$ & $-1.5\pm0.5$ & $-1.5\pm0.4$ &  $-1.5^{+0.4}_{-0.6}$ \\

\mbox{J14335012+0438461} & $0.0{^*}$ & $-0.5\pm0.5$ & $-1.3\pm0.4$ &  	$-0.2^{+0.7}_{-0.5}$ \\

\mbox{J17202427+1014397} & $0.0^{*}$ & $-0.5\pm0.5$ & $-1.0\pm0.4$ &  {} \\

\mbox{J21132391+1028051}  & $-0.5^{*}$ & $-1.5\pm0.5$ & $-1.5\pm0.4$ &  $-0.6^{+0.7}_{-0.8}$ \\

\bottomrule

\end{tabular}
\begin{tablenotes}
      \small
      \item Notes: The first column contains the 2MASS identifications of the objects. Column two presents the obtained metallicities using PyHammer templates. The results for the BT-Settl and NextGen model libraries can be found in columns three and four. The \texttt{ARIADNE} photometric estimates are shown in column five.
\end{tablenotes}
$^{*}$PyHammer offers a limited number of metallicity templates for these spectral types (-0.5, 0.0 and 0.5). Therefore, the actual metallicities could be lower.

\end{threeparttable}

\end{adjustwidth}


\end{table}

\subsection{Location in the Milky Way}

We used galactic coordinate data from GAIA DR3, as well as the weighted mean distances from Table~\ref{tab:a3}, to determine the heights above the galactic plane of our targets. The results are shown in Table \ref{tab:gal_heights}. All objects in our sample have distances to the galactic plane, either close to or exceeding 100\,pc. At the location of the Sun, the thin and thick disks have scale heights of 300 and 900\,pc, respectively \citep{2008ApJ...673..864J}.

\begin{table}[H]

\caption{Heights Above the Galactic Plane\label{tab:gal_heights}.}


\begin{adjustwidth}{-0.11\textwidth}{-0.11\textwidth}
\centering


\setlength{\tabcolsep}{6pt}

\renewcommand{\arraystretch}{1.2}

\begin{threeparttable}

\begin{tabular}{llcccccc}


\toprule

\textbf{2MASS ID} & \textbf{\textit{Gaia} ID} & \textbf{RA} &
\textbf{Dec} & \textbf{\emph{l}} & \textbf{\emph{b}} & $\bm{d_\mathbf{WMDRs}}$ & \textbf{\emph{Z}} \\

& & \textbf{[deg]} &
\textbf{[deg]} & \textbf{[deg]} & \textbf{[deg]} & \textbf{[pc]} & \textbf{[pc]} \\

\midrule

\mbox{J10392877-0715331} & 3774761926555532032 & 159.8709 & -7.2599 & 255.2559 & 43.0704 & 103.2 & 70.5 \\
\mbox{J08052401+0119568} & 3084643729579559040 & 121.3501 & 1.3320 & 220.3764 & 17.0246 & 270.6 & 79.2 \\
\mbox{J08242621+0507584} & 3093106464418234496 & 126.1097 & 5.1325 & 219.1471 & 22.9983 & 476.1 & 186.0 \\
\mbox{J11172768+1236201} & 3964903113752007040 & 169.3654 & 12.6048 & 241.7327 & 63.6429 & 398.3 & 356.9 \\
\mbox{J13262496+0547032} & 3718029085067919360 & 201.6036 & 5.7840 & 325.7950 & 67.0902 & 1073.2 & 988.5 \\
\mbox{J14335012+0438461} & 3668959152429912064 & 218.4589 & 4.6456 & 354.8227 & 56.8161 & 252.5 & 211.3 \\
\mbox{J17202427+1014397} & 4491720130084829184 & 260.1005 & 10.2436 & 31.9648 & 24.8281 & 236.1 & 99.1 \\
\mbox{J21132391+1028051} & 1744742095049192576 & 318.3499 & 10.4673 & 60.7247 & -25.1670 & 253.0 & -107.6 \\

\bottomrule

\end{tabular}

\begin{tablenotes}
      \small
      \item Notes: The first two columns contain the 2MASS and Gaia identifications of the targets. Columns three and four show the equatorial ICRS coordinates, whereas the galactic longitudes and latitudes are presented in columns five and six. The calculated weighted mean distance to the targets can be found in column seven. Column eight contains the final heights above the galactic plane.
\end{tablenotes}

\end{threeparttable}

\end{adjustwidth}


\end{table}

\noindent
 Metallicity often decreases with increasing \emph{Z}, while age often increases. Higher galactic heights contain a larger fraction of older, metal-poor populations. Surface gravity and temperature may also show an indirect relationship with galactic height, as stars farther from the galactic plane tend to belong to older stellar populations, which may have different distributions of evolutionary stages and surface gravities. However, no universal correlation between these two parameters is expected, since surface gravity primarily depends on stellar mass, radius, and evolutionary state. Based on our estimates of the stellar parameters and their galactic heights, it is evident that J13262496+0547032 exceeds the scale height boundary for the thick disk, thus we can confidently conclude that it is a halo member. We can see from Table 5 that this star has the lowest metallicity of all of our targets, which is in agreement with its large distance from the galactic plane. This object is present in the study of Li et al. (2021), who also find that it is a low-metallicity halo star. Additionally, J11172768+1236201 has a value of Z > 300 pc, suggesting that it belongs to the thick disk or halo populations. As for the rest of our targets, the high proper motions and low metallicities indicate that they are also likely either thick disk or halo members passing close to the galactic plane. Membership in the galactic thick disk or halo may provide an indication of stellar age, as these populations are generally dominated by older stars.

\section{Discussion and Conclusions}

In this paper, we used low-resolution OSIRIS/GTC spectra to determine the spectral types, as well as the most important stellar parameters, of eight high-proper-motion dwarfs. The spectral analysis was performed using templates from the PyHammer2.0 software \citep{2017AAS...22924035K, 2020ApJS..249...34R} and the CIFITS, BT-Settl, and NextGen model libraries \citep{2012RSPTA.370.2765A, Hauschildt1999NextGen}. This was supplemented by an independent photometric estimate of the temperatures, surface gravities, and metallicities via the \texttt{ARIADNE} package. Data from Gaia DR1, DR2, and DR3 \citep{GaiaDR1_2016, GaiaCollaboration2016Mission, GaiaDR2_2018, GaiaDR3_2023} were incorporated to obtain more accurate values for the distances to these objects. Finally, the heights above the galactic plane were calculated.
 
\noindent
Most of the stars in our sample are of early M-type, with two hotter (late K and F) and one colder (late M) objects. They exhibit surface gravities in the range $4.0-5.5$, which is characteristic of main-sequence field dwarfs \citep{1994ASPC...64..528B}. The effective temperatures obtained from different models are consistent with each other. The low metallicity values strongly indicate that the stars belong to the old type II stellar population. This, combined with the relatively large heights above the galactic plane, as well as the registered high proper motions, suggests that they are likely thick disk or halo members. Therefore, the observed dwarfs could be used to probe the early formation, chemical evolution, and dynamics of the Milky Way. One of our targets, J13262496+0547032, was also characterised as a low-metallicity halo star by \citet{2021ApJS..252....3L}.

\noindent
The current work provides a thorough examination of the spectral types and atmospheric parameters of our target stars. High-resolution spectra can improve the precision of the surface gravity and metallicity values, as well as provide estimates for the abundances of various chemical elements. Further insight into the properties and nature of these objects can be gained by determining their ages, periods of rotation, and whether they exhibit signs of variability or magnetic activity.

\noindent
\textbf{Acknowledgements:}
A.A. acknowledges the support of the Bulgarian NSF grant No.
KP-06-N58/3-16.11.2021. V.I. acknowledges the support of the Bulgarian NSF grant No. KP-06-N98/8-09.12.2025. This work is based on observations made with the Gran Telescopio Canarias (GTC), installed at the Spanish Observatorio del Roque de los Muchachos of the Instituto de Astrofísica de Canarias, on the island of La Palma.This work has made use of data from the European Space Agency (ESA) mission
{\it Gaia} (\url{https://www.cosmos.esa.int/gaia}), processed by the
{\it Gaia} Data Processing and Analysis Consortium (DPAC,
\url{https://www.cosmos.esa.int/web/gaia/dpac/consortium}). Funding
for the DPAC has been provided by national institutions, in particular
the institutions participating in the {\it Gaia} Multilateral
Agreement. This publication makes use of data products from the Two
Micron All Sky Survey, which is a joint project of the University of
Massachusetts and the Infrared Processing and Analysis
Center/California Institute of Technology, funded by the National
Aeronautics and Space Administration and the National Science
Foundation. This research has made use of data from the UKIRT Infrared Deep Sky Survey (UKIDSS). We acknowledge the use of the WFCAM Science Archive (WSA) for data access. This publication makes use of data products from the Wide-field Infrared Survey Explorer, which is a joint project of the
University of California, Los Angeles, and the Jet Propulsion
Laboratory/California Institute of Technology, and NEOWISE, which is a
project of the Jet Propulsion Laboratory/California Institute of
Technology. WISE and NEOWISE are funded by the National Aeronautics
and Space Administration. This publication makes use of VOSA,
developed under the Spanish Virtual Observatory
(https://svo.cab.inta-csic.es) project funded by
MCIN/AEI/10.13039/501100011033/ through grant PID2020-112949GB-I00.
VOSA has been partially updated by using funding from the European
Union's Horizon 2020 Research and Innovation Programme, under Grant
Agreement No. 776403 (EXOPLANETS-A).

\newpage
\section*{Appendix A}

\renewcommand{\thetable}{A\arabic{table}}
\setcounter{table}{0}

\begin{table}[H]

\caption{Gaia DR3 Photometry Data. \label{tab:a1}}


\begin{adjustwidth}{-0.06\textwidth}{-0.06\textwidth}
\centering


\setlength{\tabcolsep}{6pt}

\renewcommand{\arraystretch}{1.2}

\begin{threeparttable}

\begin{tabular}{llcccc}


\toprule

\textbf{2MASS ID} & \textbf{\textit{Gaia} ID} & $\bm{G_\mathbf{DR3}}$ &
$\bm{BP_\mathbf{DR3}}$ & $\bm{RP_\mathbf{DR3}}$ & \bm{r}\\

\textbf{} & \textbf{} &\textbf{[mag]} & \textbf{[mag]} &
\textbf{[mag]} & [\textbf{arcsec}]\\

\midrule

\mbox{J10392877-0715331} & 3774761926555532032 & $18.931\pm0.004$ & $21.26\pm0.15$ & $17.506\pm0.020$ & 5 \\
\mbox{J08052401+0119568} & 3084643729579559040 & $18.146\pm0.003$ & $19.60\pm0.04$ & $16.967
\pm0.008$ & 2 \\
\mbox{J08242621+0507584} & 3093106464418234496 & $17.868\pm0.003$ & $18.98\pm0.03$ & $16.849
\pm0.011$ & 2 \\
\mbox{J11172768+1236201} & 3964903113752007040 & $17.198\pm0.003$ & $17.968\pm0.018$ & $16.370
\pm0.006$ & 3 \\
\mbox{J13262496+0547032} & 3718029085067919360 & $15.114\pm0.003$ & $15.389\pm0.003$ & $14.668
\pm0.004$ & 2 \\
\mbox{J14335012+0438461} & 3668959152429912064 & $18.003\pm0.003$ & $19.38\pm0.07$ & $16.817
\pm0.011$ & 3 \\
\mbox{J17202427+1014397} & 4491720130084829184 & $17.663\pm0.003$ & $19.02\pm0.02$ & $16.520\pm0.005$ & 4 \\
\mbox{J21132391+1028051} & 1744742095049192576 & $17.570\pm0.003$ & $18.56\pm0.018$ & $16.591\pm0.007$ & 3 \\

\bottomrule

\end{tabular}

\begin{tablenotes}
      \small
      \item Notes: The first two columns contain the 2MASS and Gaia identifications of the objects. The Gaia DR3 $G$, $BP$, and $RP$ magnitudes are shown in columns three to five. The applied search radius from the 2MASS position of each target in order to retrieve it from the Gaia database can be found in column six.
\end{tablenotes}

\end{threeparttable}

\end{adjustwidth}


\end{table}

\begin{table}[H]

\caption{ 2MASS NIR and WISE MIR Photometry Data. \label{tab:a2}}

\begin{adjustwidth}{-0.09\textwidth}{-0.09\textwidth}
\centering

\setlength{\tabcolsep}{6pt}
\renewcommand{\arraystretch}{1.2}

\begin{threeparttable}

\begin{tabular}{lccccccc}

\toprule

\textbf{2MASS ID} & \bm{J} & \bm{H} & \bm{Ks} &
\bm{W1} & \bm{W2} & \bm{W3} & \bm{W4} \\

\textbf{} & \textbf{[mag]} & \textbf{[mag]} & \textbf{[mag]} &
\textbf{[mag]} & \textbf{[mag]} & \textbf{[mag]} & \textbf{[mag]} \\

\midrule

\mbox{J1039-0715} & $15.36\pm0.04$ & $15.07\pm0.06$ & $14.43\pm0.07$ & $14.42\pm0.03$ & $14.15\pm0.05$ & $11.9$ & $8.5$ \\
\mbox{J0805+0119} & $15.33\pm0.05$ & $15.17\pm0.09$ & $14.58\pm0.12$ & $14.50\pm0.03$ & $14.31\pm0.05$ & $12.5$ & $8.7$ \\
\mbox{J0824+0507} & $15.44\pm0.06$ & $15.18\pm0.09$ & $14.70\pm0.11$ & $14.66\pm0.03$ & $14.64\pm0.08$ & $12.2$ & $8.6$ \\
\mbox{J1117+1236} & $15.28\pm0.05$ & $15.03\pm0.10$ & $14.66\pm0.10$ & $14.58\pm0.03$ & $14.49\pm0.06$ & $12.4$ & $8.8$ \\
\mbox{J1326+0547} & $14.18\pm0.03$ & $13.94\pm0.04$ & $13.71\pm0.05$ & $13.80\pm0.03$ & $13.80\pm0.04$ & $12.3$ & $9.0$ \\
\mbox{J1433+0438} & $15.19\pm0.06$ & $14.87\pm0.07$ & $14.45\pm0.09$ & $14.28\pm0.03$ & $14.07\pm0.04$ & $12.8\pm0.4$ & $8.6$ \\
\mbox{J1720+1014} & $14.98\pm0.05$ & $14.67\pm0.07$ & $14.24\pm0.08$ & $14.13\pm0.03$ & $13.95\pm0.04$ & $12.0$ & $9.1$ \\
\mbox{J2113+1028} & $15.28\pm0.04$ & $15.01\pm0.08$ & $14.43\pm0.07$ & $14.45\pm0.03$ & $14.39\pm0.05$ & $12.6$ & $9.2$ \\

\bottomrule

\end{tabular}

\begin{tablenotes}
      \small
      \item Notes: The first column shows the shortened 2MASS identifications of the targets. The 2MASS $J$, $H$ and $Ks$ magnitudes can be found in columns two to four. The retrieved $W1$, $W2$, $W3$, and $W4$ WISE magnitudes are presented in columns five to eight.
\end{tablenotes}

\end{threeparttable}

\end{adjustwidth}

\end{table}

\begin{table}[H]

\caption{ Gaia Distance Data. \label{tab:a3}}


\begin{adjustwidth}{-0.09\textwidth}{-0.09\textwidth}



\setlength{\tabcolsep}{6pt}

\renewcommand{\arraystretch}{1.2}
\centering

\begin{threeparttable}

\begin{tabular}{llcccc}

\toprule

\textbf{2MASS ID} & \textbf{\textit{Gaia} ID} & $\bm{d_\mathbf{DR2}}$ &
$\bm{d_\mathbf{DR3}}$ & $\bm{d_\mathbf{DR3ph}}$ & $\bm{d_\mathbf{WMDRs}}$\\

\textbf{} & \textbf{} &\textbf{[pc]} & \textbf{[pc]} &
\textbf{[pc]}& \textbf{[pc]}\\

\midrule

\mbox{J10392877-0715331} & 3774761926555532032 & $103.3\pm 5.0 $ &
$103.3\pm 2.5 $ & $103.2\pm 2.7 $ & $103.2\pm 1.7 $ \\

\mbox{J08052401+0119568} & 3084643729579559040 & $272.43\pm 13.95$ &
$268.5\pm 8.0 $ & $272.5\pm 9.3 $ & $270.6\pm 5.6 $ \\

\mbox{J08242621+0507584} & 3093106464418234496 & $532.4\pm 58.9 $ &
$470.35\pm 29.13$ & $470.26\pm 25.04$ & $476.1\pm 18.1 $ \\

\mbox{J11172768+1236201} & 3964903113752007040 & $420.9\pm 31.7 $ &
$392.1\pm 19.0 $ & $396.1\pm 20.4 $ & $398.3\pm 12.7 $ \\

\mbox{J13262496+0547032} & 3718029085067919360 & $1341.3\pm 93.3 $ &
$1056.7\pm 32.4 $ & $1058.0\pm 31.8 $ & $1073.2\pm 22.1 $ \\

\mbox{J14335012+0438461} & 3668959152429912064 & $246.0\pm 12.3 $ &
$253.4\pm 9.6 $ & $254.8\pm 8.3 $ & $252.5\pm 5.6 $ \\

\mbox{J17202427+1014397} & 4491720130084829184 & $241.6\pm 7.1 $ &
$234.3\pm 5.0 $ & $235.1\pm 5.3 $ & $236.1\pm 3.2 $ \\

\mbox{J21132391+1028051} & 1744742095049192576 & $251.3\pm 7.9 $ &
$253.4\pm 6.6 $ & $254.6\pm 8.7 $ & $253.0\pm 4.4 $ \\

\bottomrule

\end{tabular}

\begin{tablenotes}
      \small
      \item Notes: The first two columns show the 2MASS and Gaia identifications of the targets. The retrieved Gaia DR2 and DR3 distances are presented in columns three to five. Column six contains weighted mean of the distances in columns three, four, and five.
\end{tablenotes}

\end{threeparttable}

\end{adjustwidth}



\end{table}

\begin{table}[H]

\caption{ 2MASS NIR and Gaia Optical Absolute Magnitudes. \label{tab:a4}}

\begin{adjustwidth}{-0.09\textwidth}{-0.09\textwidth}
\centering

\setlength{\tabcolsep}{6pt}
\renewcommand{\arraystretch}{1.2}

\begin{threeparttable}

\begin{tabular}{lcccccccc}

\toprule

\textbf{2MASS ID} & $\bm{M{_J}}$ & $\bm{M{_H}}$ & $\bm{M{_{Ks}}}$ &
\bm{(J-Ks)} & $\bm{M{_G}}$ & $\bm{M{_{BP}}}$ & $\bm{M{_{RP}}}$ & \bm{(BP-RP)} \\

& \textbf{[mag]} & \textbf{[mag]} & \textbf{[mag]} &
\textbf{[mag]} & \textbf{[mag]} & \textbf{[mag]} & \textbf{[mag]} &
\textbf{[mag]}\\

\midrule

\mbox{J1039-0715} & $10.29\pm0.06$ & $10.00\pm0.07$ & $9.36\pm0.08$ & $0.93\pm0.08$ & $13.86\pm0.04$ & $16.19\pm0.15$ & $12.44$ & $3.75$ \\
\mbox{J0805+0119} & $8.16\pm0.07$ & $8.00\pm0.10$ & $7.41\pm0.13$ & $0.75\pm0.13$ & $10.98\pm0.05$ & $12.44\pm0.06$ & $9.79$ & $2.65$ \\
\mbox{J0824+0507} & $7.05\pm0.11$ & $6.79\pm0.13$ & $6.31\pm0.14$ & $0.74\pm0.13$ & $9.48\pm0.08$ & $10.59\pm0.09$ & $8.49$ & $2.10$ \\
\mbox{J1117+1236} & $7.28\pm0.09$ & $7.03\pm0.12$ & $6.66\pm0.12$ & $0.62\pm0.11$ & $9.20\pm0.07$ & $9.97\pm0.07$ & $8.38$ & $1.59$ \\
\mbox{J1326+0547} & $4.03\pm0.05$ & $3.79\pm0.06$ & $3.56\pm0.07$ & $0.47\pm0.06$ & $4.96\pm0.05$ & $5.24\pm0.05$ & $4.55$ & $0.69$ \\
\mbox{J1433+0438} & $8.18\pm0.07$ & $7.86\pm0.08$ & $7.44\pm0.10$ & $0.74\pm0.11$ & $10.99\pm0.05$ & $12.37\pm0.09$ & $9.79$ & $2.58$ \\
\mbox{J1720+1014} & $8.12\pm0.06$ & $7.81\pm0.07$ & $7.37\pm0.08$ & $0.74\pm0.09$ & $10.80\pm0.03$ & $12.16\pm0.04$ & $9.66$ & $2.50$ \\
\mbox{J2113+1028} & $8.27\pm0.05$ & $7.99\pm0.09$ & $7.42\pm0.08$ & $0.85\pm0.08$ & $10.55\pm0.04$ & $11.54\pm0.04$ & $9.56$ & $1.98$ \\

\bottomrule

\end{tabular}

\begin{tablenotes}
      \small
      \item Notes: The first column shows the shortened 2MASS identifications of the targets. The calculated absolute magnitudes in the 2MASS $J$, $H$, and $Ks$ filters can be found in columns two, three and four. The $(J-Ks)$ colour is presented in column five. The absolute $G$, $BP$, and $RP$ magnitudes of the objects are shown in columns six to eight, followed by the $(BP-RP)$ colour in column nine.
\end{tablenotes}

\end{threeparttable}

\end{adjustwidth}

\end{table}

\begin{table}[H]

\caption{2MASS and UKIDSS $J$, $H$ and $K$ Magnitudes.\label{tab:a5}}

\begin{adjustwidth}{-0.09\textwidth}{-0.09\textwidth}
\centering

\setlength{\tabcolsep}{6pt}
\renewcommand{\arraystretch}{1.2}

\begin{threeparttable}

\begin{tabular}{lcccccc}

\toprule

\textbf{2MASS ID} & \textbf{2MASS $\bm{J}$} & \textbf{2MASS $\bm{H}$} & \textbf{2MASS $\bm{Ks}$} &
\textbf{UKIDSS $\bm{J}$} & \textbf{UKIDSS $\bm{H}$} & \textbf{UKIDSS $\bm{K}$} \\

\textbf{} & \textbf{[mag]} & \textbf{[mag]} & \textbf{[mag]} &
\textbf{[mag]} & \textbf{[mag]} & \textbf{[mag]} \\

\midrule

\mbox{J0824+0507} & $15.44\pm0.06$ & $15.18\pm0.09$ & $14.70\pm0.11$ & $15.499\pm0.005$ & $15.019\pm0.008$ & $14.78\pm0.009$  \\
\mbox{J1117+1236} & $15.28\pm0.05$ & $15.03\pm0.10$ & $14.66\pm0.10$ & $15.367\pm0.005$ & $14.905\pm0.005$ & 
$14.716\pm0.008$ \\
\mbox{J1326+0547} & $14.18\pm0.03$ & $13.94\pm0.04$ & $13.71\pm0.05$ & $14.132\pm0.003$ & $13.853\pm0.003$ & 
$13.808\pm0.005$ \\
\mbox{J1433+0438} & $15.19\pm0.06$ & $14.87\pm0.07$ & $14.45\pm0.09$ & $15.252\pm0.006$ & $14.826\pm0.007$ & $14.522\pm0.008$ \\

\bottomrule

\end{tabular}

\begin{tablenotes}
      \small
      \item Notes: The first column shows the shortened 2MASS identifications of four of the targets. The 2MASS $J$, $H$ and $Ks$ magnitudes can be found in columns two to four. The retrieved $J$, $H$ and $K$ UKIDSS magnitudes are presented in columns five to seven.
\end{tablenotes}

\end{threeparttable}

\end{adjustwidth}

\end{table}

\begin{table}[H]

\caption{Comparison Between the 2MASS and UKIDSS $(J-H)$ and $(H-K)$ Colours. \label{tab:a6}}

\begin{adjustwidth}{-0.09\textwidth}{-0.09\textwidth}
\centering

\setlength{\tabcolsep}{6pt}
\renewcommand{\arraystretch}{1.2}

\begin{threeparttable}

\begin{tabular}{lcccc}

\toprule

\textbf{2MASS ID} & \textbf{2MASS $\bm{(J-H)}$} & \textbf{2MASS $\bm{(H-Ks)}$} &
\textbf{UKIDSS $\bm{(J-H)}$} & \textbf{UKIDSS $\bm{(H-K)}$} \\

\textbf{} & \textbf{[mag]} & \textbf{[mag]} & \textbf{[mag]} &
\textbf{[mag]} \\

\midrule

\mbox{J08242621+0507584} & $0.26\pm0.11$ & $0.48\pm0.14$ & $0.480\pm0.009$ & $0.239\pm0.012$\\
\mbox{J11172768+1236201} & $0.24\pm0.11$ & $0.37\pm0.14$ & $0.462\pm0.007$ & $0.189\pm0.009$ \\
\mbox{J13262496+0547032} & $0.24\pm0.05$ & $0.23\pm0.07$ & $0.279\pm0.004$ & $0.045\pm0.006$ \\
\mbox{J14335012+0438461} & $0.31\pm0.09$ & $0.43\pm0.11$ & $0.426\pm0.009$ & $0.304\pm0.011$ \\

\bottomrule

\end{tabular}

\begin{tablenotes}
      \small
      \item Notes: The first column shows the 2MASS identifications of four of the targets. The 2MASS $(J-H)$ and $(H-Ks)$ colours can be found in columns two and three. Columns four and five show the UKIDSS $(J-H)$ and $(H-K)$ colours.
\end{tablenotes}

\end{threeparttable}

\end{adjustwidth}

\end{table}

\newpage
\bibliographystyle{raa}
\bibliography{bibliography_ms2026-0620}

\label{lastpage}

\end{document}